\documentclass[aps,pre,twocolumn,amsmath,amssymb,superscriptaddress,floatfix]{revtex4-2}
\usepackage{graphicx}% Include figure files
\usepackage{dcolumn}% Align table columns on decimal point
\usepackage{bm}% bold math
\usepackage{CJK}
\usepackage{booktabs} % 用于绘制专业表格
\usepackage{multirow}
\usepackage[colorlinks,bookmarks=false,citecolor=blue,linkcolor=red,urlcolor=blue]{hyperref}

\begin{document}
	\begin{CJK*}{UTF8}{gbsn}
	
	\title{Competitive Escape Mechanisms and Two Rate Scales in the Scaling of Hysteresis}
	\author{Xingchen Li }
    \affiliation{School of Physics and Astronomy, Beijing Normal University, and Key Laboratory of Multiscale Spin Physics (Beijing Normal University), Ministry of Education, Beijing 100875, China}
	\author{XiaKai Zhang}
    \affiliation{School of Physics and Astronomy, Beijing Normal University, and Key Laboratory of Multiscale Spin Physics (Beijing Normal University), Ministry of Education, Beijing 100875, China}
	\author{Ce Wang}
    \affiliation{School of Physics and Astronomy, Beijing Normal University, and Key Laboratory of Multiscale Spin Physics (Beijing Normal University), Ministry of Education, Beijing 100875, China}
	\author{Wenan Guo}
    \affiliation{School of Physics and Astronomy, Beijing Normal University, and Key Laboratory of Multiscale Spin Physics (Beijing Normal University), Ministry of Education, Beijing 100875, China}
	\email{waguo@bnu.edu.cn}
	\date{\today}
	
	\begin{abstract}
The scaling behavior of the excess hysteresis-loop area in the presence of thermal fluctuations remains unsettled, with widely varying exponents reported in different models and experiments. By nondimensionalizing the stochastic Langevin equation for a $\phi^4$ model under a triangular field sweep, we reduce the dynamics to a problem governed by the dimensionless temperature $\theta$ and sweep rate $\rho$. Using the logarithmic rate derivative of the hysteresis-loop area, we test power-law scaling without determining a rate-independent offset. We find scaling exponents of 2/3 at high rates and 1 at sufficiently low rates, with no evidence for a temperature-independent exponent of 1/3 over the range studied. By analyzing the first-escape field and the Fokker-Planck spectrum, we identify two characteristic rate scales. The competition between thermal activation and deterministic delayed switching defines a crossover rate $\rho_\times$, which we estimate using a parameter-free two-channel approximation based on the frozen-field absorbing Fokker--Planck spectrum. This rate grows nearly linearly with $\theta$. For $\rho>\rho_\times$, the normalized area-response curves at different temperatures exhibit a local collapse as functions of $\rho/\rho_\times$. Far below $\rho_\times$, most trajectories escape before $h = 0$, and repeated barrier crossings become frequent. Equilibrium mixing then introduces a second rate scale $\rho_{\mathrm{ad}}$, which decreases exponentially upon cooling. Below $\rho_{\mathrm{ad}}$, the hysteresis-loop area scales linearly with the sweep rate, with  ${\cal A}/\theta \simeq \pi \rho/\rho_{\rm ad}$. The distinct temperature dependences of the two scales preclude rescaling that captures both crossovers. Consequently, even at fixed model parameters, different rate windows may exhibit distinct effective power laws, with no single exponent describing the entire rate range.
	\end{abstract}
	
	\maketitle
	
	\section{Introduction}

    Dynamic hysteresis is one of the most common nonequilibrium responses in driven systems and reflects the dependence of the system state on its driving history. In magnetic materials, ferroelectrics, optical bistable systems, strongly correlated electron systems, and cold-atom systems, a finite sweep rate $R$ 
in the driving field can cause the system response to lag behind, producing a rate-dependent ensemble-averaged hysteresis-loop area $\mathcal{A}$\cite{He1993, Hohl1995, Liu1999, Lee2016, Bar2018}.
    The excess hysteresis-loop area $\mathcal{A}-\mathcal{A}_0$ often follows a power law,  $\mathcal{A}-\mathcal{A}_0 \sim R^\alpha$, where $\mathcal{A}_0$ is the quasi-static ($R\to 0$) hysteresis area.
    However, the exponent $\alpha$ reported for different systems and over different rate windows varies widely
    \cite{Jung1990, He1993, Jiang-cofilms1995, Hohl1995, Zheng1998, Liu1999, Lee2016, Bar2018, Kundu2023, Sun2026}.

    In the athermal limit (temperature $T\to 0$), the scaling of $\mathcal{A}-\mathcal{A}_0$ is well understood, and $\alpha=2/3$ is obtained using different 
	methods \cite{ZhongFan2005, ZhongFan2024, ZhongFan2026, Luse1994, Wu2025, Kundu2023, chenmiao-prl2026} 
    and verified in studies of Ising models and optical bistability \cite{Jung1990, Hohl1995, Zheng1998}.
    With thermal fluctuations included, the hysteretic response exhibits a more complex dependence on the field sweep rate. Exponents reported in diverse models and experiments span a broad range from values near $1/3$ to values near $2/3$ \cite{Jung1990, He1993, Hohl1995, Zheng1998, Liu1999, Lee2016, Bar2018, Kundu2023, Sun2026, ZhongFan1998, Sides1998}. For the excess loop area, Sun et al. proposed a crossover from a $2/3$ power law to a $1/3$ power law as the sweep rate decreases \cite{Sun2026}.
Chen et al. \cite{chenmiao-prl2026, chenmiao-pre2026} have established a coercivity landscape for a driven stochastic $\phi^4$ model, 
identifying distinct dynamical regimes and explaining the coercivity plateau through the interplay of finite-time and finite-size 
effects associated with noise-induced fluctuations.
Separately, Zhong and collaborators \cite{ZhongFan2024, ZhongFan2026} developed a complete scaling theory for field-driven first-order phase transitions, deriving covariant scaling relations for the parameters of the Langevin equation. Chen et al. \cite{chenmiao-pre2026} provided numerical evidence consistent with this theory by demonstrating the collapse of hysteresis 
curves under coordinated rescaling of the model parameters. Importantly, effective exponents measured along fixed-parameter driving paths may still depend on the driving rate, noise strength, and parameters of the potential, 
since other dimensionless combinations entering the scaling function are not fixed.

Previous studies have related rate-dependent hysteresis to the competition between the sweep time and the interwell transition time. This viewpoint has been used to describe jump-field distributions in a swept Landau potential \cite{Mahato1993} and the crossover in excess-work scaling of the Curie--Weiss model, associated with whether both phases can be explored during the drive \cite{Wu2025}.
However, how first escape and repeated interwell transitions separately influence the hysteresis-loop area, and whether they can be characterized by distinct rate scales, remains to be understood.

Here, we take a complementary approach by nondimensionalizing the stochastic Langevin equation under a triangular field sweep, reducing the dynamics to a problem governed by two independent control parameters: the dimensionless temperature $\theta$ and sweep rate $\rho$. 
We first investigate the power-law behavior of the excess hysteresis-loop area as a function of $\rho$ at fixed $\theta$. 
By examining the rate dependence of the loop area using its logarithmic rate derivative, which eliminates a rate-independent offset without requiring its independent determination,  we find no evidence for a temperature-independent exponent $\alpha=1/3$ over the studied range.
Motivated by the coercivity-plateau scaling \(v_P\sim\sigma^2\) reported by Chen et al. \cite{chenmiao-prl2026}, we further examine 
whether the corresponding dimensionless rate \(\rho/\theta\) can organize the hysteresis responses across temperatures.
We find the dynamics can be divided into two regimes according to whether the system is likely  to 
remain in its initial well until the field crosses zero. In the former regime, a two-channel approximation based on the absorbing Fokker--Planck spectrum describes the competition between thermal escape and deterministic delayed switching,  yielding a crossover rate $\rho_\times$ that grows nearly linearly with $\theta$. 
Rescaling the sweep rate by $\rho_\times$ produces a local collapse of the normalized logarithmic area responses across temperatures, but reveals no additional power-law regime beyond the high-rate $2/3$ behavior within this collapsed regime.
In the latter regime, repeated interwell transitions become important, and we identify an adiabatic mixing scale $\rho_{\rm ad}$ from the zero-flux Fokker--Planck spectrum. Below this scale, the area curves at different temperatures collapse onto the linear relation $\mathcal{A}/\theta=\pi\rho/\rho_{\rm ad}$. 
Since \(\rho_\times\) increases approximately linearly with \(\theta\), whereas \(\rho_{\rm ad}\) is exponentially suppressed at low temperatures, no single temperature-dependent rescaling of the sweep rate can capture both dynamical crossovers.

    The paper is organized as follows.
    In Sec.~\ref{sec:model}, we introduce the overdamped stochastic model and directly test finite-window hysteresis-area scaling without estimating an additive offset.
    In Sec.~\ref{crossover-rate}, we focus on the regime where the system is likely to remain in the initial well until the field crosses zero.
    We introduce a first-escape probe and a two-channel approximation, then  obtain a crossover rate and show that it leads to local collapse across temperatures.
    In Sec.~\ref{sec:adiabatic}, we consider the regime where the system is unlikely to remain in its initial well until the field crosses zero.  We identify the adiabatic mixing scale, and analyze the near-equilibrium linear response at lower rates.
    Sec.~\ref{sec:discussion} summarizes and discusses the main results.
    
	\section{model and numerical results}\label{sec:model}
    
	We consider a spatially uniform overdamped stochastic $\phi^4$ model\cite{Kundu2023}.  This minimal setting contains both a deterministic loss of metastability and noise-induced transitions, while avoiding additional effects from spatial fluctuations, inertia, or a nonlinear driving protocol.

	Let $\phi$ denote the order parameter.  Its overdamped Langevin dynamics is given by
		\begin{equation}
		\frac{\mathrm d\phi}{\mathrm dt} =-\lambda\left(a_2\phi+a_4\phi^3-H\right) +\sqrt{2\lambda T}\,\xi(t),
	\end{equation}
where $a_2<0$ and $a_4>0$ define a quartic double-well potential, $\lambda>0$ is the kinetic coefficient, temperature $T$ sets the additive-noise strength, and $H$ is the externally controlled field.  The Gaussian white noise $\xi(t)$ obeys
		\begin{equation}
		\langle\xi(t)\rangle=0,
		\qquad
		\langle\xi(t)\xi(t')\rangle=\delta(t-t').
	\end{equation}
The control field $H(t)$ is a periodically repeated symmetric triangular wave of amplitude $H_{\max}$ and sweep rate $R$,
        \begin{equation}
    \left|\frac{\mathrm dH}{\mathrm dt}\right|=R,
    \end{equation}
with $-H_{\max}\le H(t)\le H_{\max}$.
The choice of time origin fixes only the phase of the protocol and has no physical significance.
For numerical convenience, we set \(t=0\) at the negative turning point, \(H(0)=-H_{\max}\), and initialize the trajectories near the stable left branch.
    
Introducing characteristic scales for time $t_0=1/(\lambda|a_2|)$, order parameter  $\phi_0=\sqrt{|a_2|/a_4}$, external field $H_0=\sqrt{|a_2|^3/a_4}$, and temperature $T_0=|a_2|^2/a_4$,
we define the dimensionless time $s=t/t_0$, the order parameter $x=\phi/\phi_0$, the external field $h=H/H_0$, and the temperature $\theta=T/T_0$. Upon rescaling the Gaussian white noise as $\eta(s)=\sqrt{t_0}\xi(t)$, such that $\langle\eta(s)\eta(s')\rangle=\delta(s-s')$, 
we obtain the dimensionless Langevin equation
\begin{equation}\label{Eq:Lgeq}
		\frac{\mathrm{d}x}{\mathrm{d}s} =\left(x-x^3+h\right) +\sqrt{2\theta}\,\eta(s),
\end{equation}
which is a spatially uniform overdamped quartic model. This dimensionless form is equivalent to the standard stochastic dynamics of a driven quartic double-well potential studied previously\cite{Mahato1993, Berglund-2002}, with the present work employing a triangular field-sweep protocol.  The driven dynamics is therefore controlled by the dimensionless temperature $\theta$ and the dimensionless sweep rate $\rho\equiv |{\mathrm d} h/{\mathrm d} s| = R/R_0$ with $R_0=H_0/t_0$.
For a fixed dimensionless driving protocol and initial preparation, parameter sets with the same $(\rho,\theta)$ yield the same dimensionless response.
    
Without noise ($\theta=0$), the deterministic drift of $x$ is generated by the dimensionless potential	
	\begin{equation}\label{eq:U}
		U(x;h)=-\frac{x^2}{2}+\frac{x^4}{4}-hx,
	\end{equation}
which has two local minima separated by an unstable local maximum. 
Upon increasing $h$, a metastable minimum merges with the adjacent barrier top in a saddle-node bifurcation.  Solving $\partial_xU=\partial_x^2U=0$ gives, for the upward-sweep spinodal,
	\begin{equation}
		x_s=-\frac{1}{\sqrt3}, \qquad
		h_s=\frac{2}{3\sqrt3} \simeq 0.384900.
	\end{equation}
The downward-sweep spinodal follows from the symmetry $(x,h)\rightarrow(-x,-h)$.

    The single-trajectory oriented loop area can be calculated as follows:
    \begin{equation}
        \begin{aligned}
			A
			=-\oint x\,\mathrm dh
			=\int_{-h_{\max}}^{h_{\max}}
			\left[x^{\downarrow}(h)-x^{\uparrow}(h)\right]\mathrm dh,
		\end{aligned}
        \label{Eq:looparea}
    \end{equation}
The ensemble-averaged hysteresis-loop area is then defined as
\begin{equation}
    \mathcal{A} = \langle A \rangle.
\end{equation}
    
For each $(\rho,\theta)$, independent trajectories are obtained by integrating Eq.~(\ref{Eq:Lgeq}) using the Euler--Maruyama scheme \cite{Kloeden1992, chenmiao-pre2026, chenmiao-prl2026}, from which we estimate $\mathcal A$ and its sampling uncertainty. 

In all numerical simulations, the dimensionless field amplitude $h_{\max}$ is taken to be sufficiently large to achieve approximate saturation of the hysteresis-loop area over the ranges of $\theta$ and $\rho$ studied here (e.g., $h_{\max}\simeq130$ at $\rho=100$).
The trajectories are initialized near the stable left branch at the negative turning point, and the loop area $A$ in Eq.~(\ref{Eq:looparea}) is evaluated over the first field cycle.
With this saturation condition, our simulations do not exhibit the contraction and eventual disappearance of hysteresis associated with non-saturating field amplitudes at high driving rates \cite{chenmiao-prl2026}.

\begin{figure*}[htbp]
		\centering
		\includegraphics[
		width=0.96\textwidth
		]{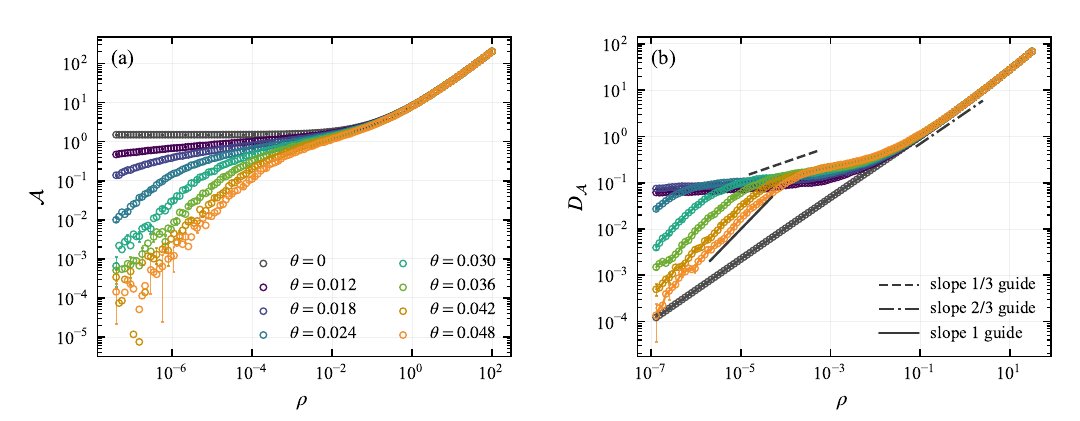}
		\caption{
			Test of macroscopic hysteresis-area scaling without determining a rate-independent offset.
			(a) Ensemble-averaged oriented loop area
			$\mathcal A=\langle A\rangle$, with
            $A=-\oint x\,\mathrm dh$, versus the dimensionless sweep rate $\rho$ for
			eight values of $\theta$.  
			(b) Logarithmic area response
			$D_{\mathcal A}=\partial\mathcal A/\partial\ln\rho$.  The derivative
			is obtained from a second-order local polynomial on the uniform $\ln\rho$ grid;
			points within half a smoothing window of either endpoint are omitted, and
			selected error bars show uncertainties propagated from the SEM of the area.
			The $1/3$, $2/3$ and $1$ lines are slope guides, not fitted laws.
		}
		\label{fig:area_vs_rate}
	\end{figure*}

Figure~\ref{fig:area_vs_rate}(a) displays $\mathcal A(\rho, \theta)$ versus $\rho$ on a log-log scale for different values of $\theta$.
    The curves approach the noise-free result on the relatively high-rate side and separate increasingly as the rate is lowered.

In previous studies of hysteresis scaling, the quasi-static area $\mathcal A_0$ is often subtracted before performing power-law fits~\cite{Kundu2023,Sun2026}. Similarly, in analyzing coercivity scaling, Chen~et~al. introduce a plateau value $H_{\rm P}$ and subtract it from the coercivity $H_c$ prior to fitting~\cite{chenmiao-prl2026}. These approaches require determining an additive constant that must be removed to isolate the scaling behavior. Here, we introduce a logarithmic derivative method that eliminates this constant without independent determination.

Accounting for the additive constant $\mathcal{A}_{\rm off}(\theta)$, over a finite sweep rate interval, $\mathcal{A}$ can be written as:

    \begin{equation}\label{Eq:Apower}
		\mathcal A(\rho,\theta) = B(\theta)\rho^\alpha + \mathcal A_{\rm off}(\theta),
	\end{equation}

The log-rate derivative, which eliminates the rate-independent offset $\mathcal{A}_{\rm off}(\theta)$ without requiring its independent determination, is defined as
	\begin{equation}\label{eq:DA}
		D_{\mathcal A}(\rho,\theta) = \frac{\partial\mathcal A(\rho,\theta)} {\partial\ln\rho}=\alpha B(\theta)\rho^\alpha,
	\end{equation}
and evaluated numerically via a 15-point second-order Savitzky--Golay filter\cite{SavitzkyGolay1964} on a uniform $\ln \rho$ grid (endpoints excluded, with uncertainties propagated from the SEM of the area).
The exponent $\alpha$ can then be examined without requiring an independent determination of $\mathcal{A}_{\rm off}(\theta)$.

Figure~\ref{fig:area_vs_rate}(b) shows $D_{\mathcal A}$ versus $\rho$ on a log-log scale. 
    Curves for different values of $\theta$ over the same rate interval $10^{-5}<\rho<10^{-1}$ exhibit clear curvature rather than parallel straight behavior, and therefore do not support the power law form in Eq.(\ref{Eq:Apower}) 	
with a $\theta$-independent exponent $\alpha=1/3$ over that interval.  
On the other hand, on the relatively high-rate side, the curves approach the noise-free response and are compatible with the exponent $\alpha=2/3$, which persists, within our resolution, up to the highest rates shown in Fig.~\ref{fig:area_vs_rate}(b); no deviation toward the $\alpha=1/2$ or $\alpha=3/5$ regimes is resolved over the simulated range. 
At sufficiently low sweep rates, with the relevant rate scale depending on $\theta$, we see $\alpha=1$.

To explain the numerical results, we develop a theoretical framework below based on the first-escape field
and Fokker--Planck spectral calculations, identifying two characteristic rate scales that govern
distinct dynamical regimes. 

We note that the rate window studied here does not extend to the very-high-rate regimes in which the $1/2$ and $3/5$ scaling behaviors have been reported or predicted \cite{chenmiao-prl2026, chenmiao-pre2026, ZhongFan2026}. Throughout this work, the high-rate regime refers to the high-rate side of the simulated window, where the observed $2/3$ scaling is consistent with spinodal-controlled dynamics. The crossover to these very-high-rate regimes is beyond the scope of the present study.

\section{Scaling collapse across temperatures above the crossover rate}	
\label{crossover-rate}
In this section, we derive a crossover rate $\rho_\times$ as a function of the dimensionless temperature $\theta$, beyond which the data for $D_{\mathcal A}(\rho, \theta)$ at different temperatures collapse onto a single scaling curve $f(\rho/\rho_\times)$.  This result is verified by the numerical solutions of the Langevin dynamics for different temperatures.

	\subsection{First-escape field}
	\label{subsec:first_cross}
To characterize the departure from the noise-free dynamics, it is essential to study the escape behavior in the presence of thermal fluctuations\cite{Mahato1993}. 
 We take the first-escape field as a probe of hysteresis and thereby analyze the characteristic rate scales present in the hysteresis phenomenon.

    \begin{figure*}[htbp]
		\centering
		\includegraphics[
		width=0.96\textwidth
		]{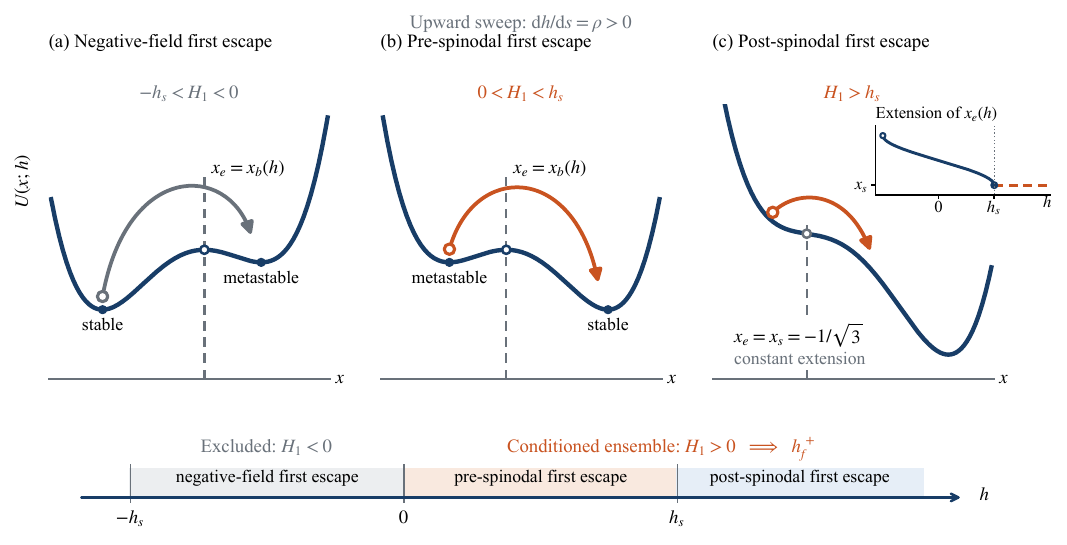}
		\caption{
			Definition of the first-escape field $H_1$ and the conditioned probe $h_f^+$ during an upward sweep. Blue curves show $U(x;h)$, and vertical dashed lines mark $x_e(h)$. (a) Noise-induced first escape at $-h_s<H_1<0$ occurs against the field bias. (b) First escape at $0<H_1<h_s$ leaves the metastable left well for the field-favored right well. (c) For $H_1>h_s$, the barrier is absent and first escape is recorded when $x$ reaches the fixed threshold $x_s=-1/\sqrt{3}$. The small plot on the right shows $x_b(h)$ and its constant continuation as $x_e(h)$ for $h\geq h_s$. The lower strip illustrates the conditioning $h_f^+=H_1\mid H_1>0$: events in (b) and (c) are retained, whereas negative-field first escapes are excluded. 
		}
		\label{fig:first_escape_schematic}
	\end{figure*}

Consider the upward sweep (the downward sweep can be handled analogously). 
For $h_s> h(s) >-h_s$, see Fig. \ref{fig:first_escape_schematic}(a) and (b), two potential wells separated by a potential barrier coexist.
Let $x_b(h)$ denote the unstable stationary point of the system at field $h(s)$. Since metastability is lost at the spinodals, $x_b(h)$ is well defined only for $-h_s<h(s)<h_s$. We extend $x_b(h)$ to an escape threshold $x_e(h)$ by setting $x_e(h)=x_b(h)$ for $-h_s<h<h_s$ and $x_e(h)=x_s=-1/\sqrt{3}$ for $h\geq h_s$; see Fig.~\ref{fig:first_escape_schematic}(c). 
 The first-escape field $H_1$ is then defined as the field value $h(s_1)$ at the first time $s_1$ at which $x$, initially in the left well, crosses $x_e(h(s_1))$, i.e., $H_1 = h(s_1)$, where $s_1 = \min\{ s : x(s) \ge x_e(h(s)) \}$. 
 
It is possible that the escape occurs at $H_1<0$ due to thermal fluctuation.
We denote by 
\begin{equation}\label{eq:S_0}
    S_0=P(H_1>0),
\end{equation}
the probability that the first escape occurs after $h=0$, and by $h_f^+ = H_1\big|_{H_1>0}$ the conditional first-escape field of the trajectories satisfying $H_1>0$.
The empirical fraction $S_{\rm spinodal}$ of trajectories whose first-escape field lies beyond the spinodal region is defined as
                \begin{equation}
                        S_{\rm spinodal}
                        =
                        P(h_f^+>h_{\rm s}).
                \end{equation}
We also define $h_{\rm det}(\rho) \equiv h_f^+(\theta=0) $, which is the noise-free conditional first-escape field, as a baseline.

 \begin{figure*}[htbp]
                        \centering
                        \includegraphics[
                        width=0.96\textwidth
                        ]{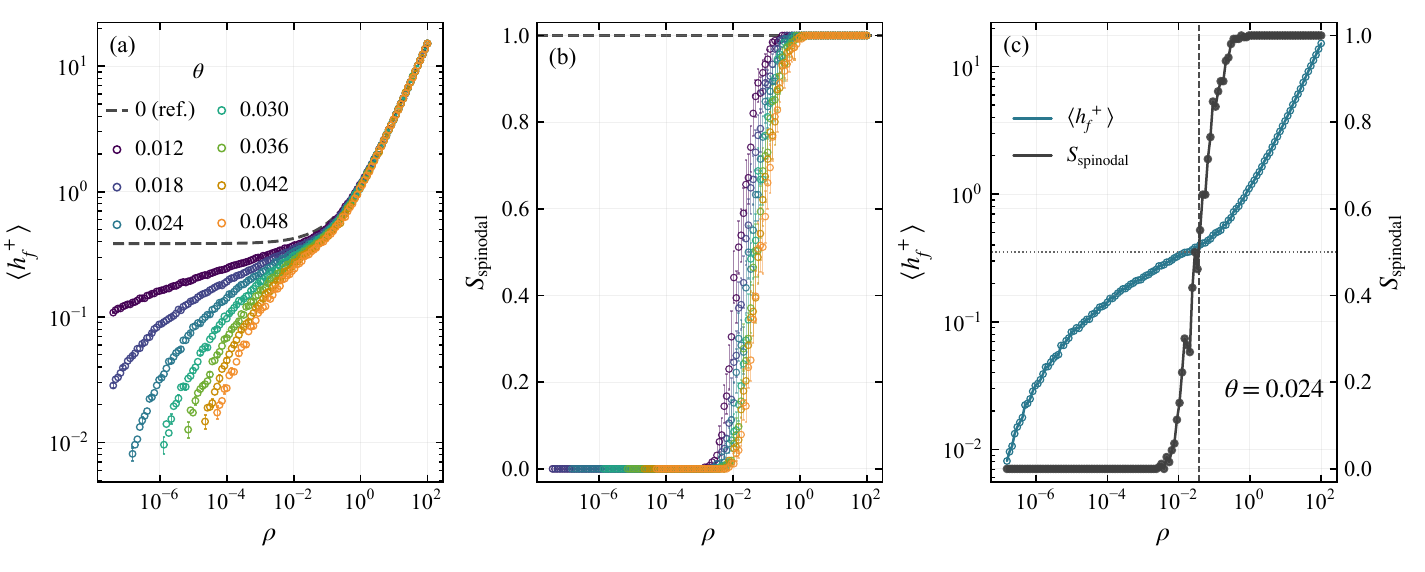}
                        \caption{
                                Direct Langevin evidence for the departure of the conditional first-escape field from the noise-free baseline. (a) The conditional mean $\langle h_f^+\rangle$ for different temperatures; the gray dashed curve denotes the deterministic result at $\theta=0$. (b) The empirical post-spinodal fraction $S_{\rm spinodal}$. (c) Comparison of the two observables at $\theta=0.024$. The horizontal dotted line marks $h_s$, and the vertical dashed line marks $S_{\rm spinodal}=1/2$.
                        }
                        \label{fig:sde_escape}
\end{figure*}
 By solving Eq.(\ref{Eq:Lgeq}) numerically, we obtain 
the results for  $\langle h_f^+\rangle$ and $S_{\rm spinodal}$ as functions of $\rho$ for different $\theta$, as shown in Fig.~\ref{fig:sde_escape}(a) and (b), respectively.
$\langle h_f^+\rangle$ remains close to the noise-free baseline $h_{\rm det}$ at high sweep rates and shifts to smaller fields as the rate is reduced. Over the same range, $S_{\rm spinodal}$ for $\theta >0$ decreases, indicating that an increasing fraction of trajectories escape before the spinodal point is reached. At $\theta=0$, where the noise-free dynamics permits no escape before the spinodal, $S_{\rm spinodal}=1$ for all $\rho$. Figure ~\ref{fig:sde_escape}(c) shows, with $\theta=0.024$ as a representative case, that the pronounced changes in these two observables occur over essentially the same rate range; the same correspondence is observed at all temperatures studied.

 Since first escape before the spinodal is absent in the noise-free dynamics, the observed correspondence suggests that the finite-temperature departure may be associated with the redistribution of probability mass toward earlier, thermally activated escape.

\subsection{Escape probability from Fokker-Planck equation}
To determine whether pre-spinodal escape can account for this departure, we need its field-dependent probability. We compute this probability by accumulating the principal decay rate of an absorbing Fokker--Planck (FP) operator at fixed $h$ along the sweep \cite{Sivasubramanian2004, Talkner2004}.

 At a fixed field $h$, the probability density $p(x,s)$ of the system evolves according to the following FP equation:
	\begin{equation}\label{eq:FP}
		\frac{\partial}{\partial s} p(x,s) = {\mathcal L}_h  p(x,s)
	\end{equation}
with the FP operator
		\begin{equation}
		{\mathcal L}_h =\frac{\partial}{\partial x} (-x+x^3-h) 
		+
		\theta\frac{\partial^2 }{\partial x^2}.
	\end{equation}  
The equation is equivalent to the dimensionless Langevin equation Eq.~\eqref{Eq:Lgeq}.

For upward sweep, at stage $0 < h < h_s$, see Fig. \ref{fig:first_escape_schematic}(b), it is suitable to impose a zero-flux boundary sufficiently far to the left and an absorbing boundary at $x = x_b(h)$,  leading to the eigenvalue problem \cite{Risken1996}：
		\begin{equation}\label{eq:eigen_eq}
		\mathcal L_h\phi_n = -\kappa_n(h,\theta)\phi_n, 
	\end{equation}
with eigenvalues satisfying $0<\kappa_0(h,\theta)<\kappa_1(h,\theta)<\cdots$.	
Expanding $p(x,s)$ in the eigenfunctions of $\phi_n$, the general solution takes the form $p(x,s)=\sum_n c_n \phi_n(x,h)e^{-\kappa_n s}$, where the coefficients $c_n$ are fixed by the initial condition.
Owing to the absorbing boundary, there is no zero eigenvalue and, therefore  there is no stationary distribution.
The principal eigenvalue $\kappa_0(h)$ governs the long-time escape rate of the system, which is found numerically\cite{chang1970}.

Assuming sufficiently rapid relaxation within the surviving ensemble,
we apply the frozen-field approximation\cite{Talkner2004}: the instantaneous escape rate $\kappa_0(h,\theta)$ is accumulated along the sweep to approximate 
the surviving ensemble rather than the full time-dependent FP solution. Since $dh/ds=\rho$, the survival probability $S_+(h)$, the probability that $h_f^+$ exceeds $h$, is approximated by
		\begin{equation}\label{eq:FP_s_+}
			S_+^{\rm FP}(h) = \exp\!\left[-\frac1\rho\int_0^h\kappa_0(h',\theta)\,\mathrm{d}h'\right],
		\end{equation}
        and the corresponding first-escape probability density $f_+(h)=-\partial_h S_+(h)$, with $f_+(h)\,{\rm d}h$ the probability of first escape within the field interval $(h,h+{\rm d}h)$, is approximated by 
		\begin{equation}\label{eq:FP_f_+}
			f_+^{\rm FP}(h) = \frac{\kappa_0(h,\theta)}{\rho}S_+^{\rm FP}(h).
		\end{equation}
Thus, $f_+^{\rm FP}(h)$ gives the continuous distribution of first-escape fields below $h_{\rm s}$, while $S_+^{\rm FP}(h_{\rm s})$, which is the frozen-field approximation of the empirical fraction $S_{\rm spinodal}$, gives the probability of surviving without escape up to $h_{\rm s}$. These are the two ingredients required for the construction below.

This construction describes only the conditional ensemble of trajectories whose first escape occurs after $h=0$: the hazard integral in Eq.~\eqref{eq:FP_s_+} starts at $h=0$, so escapes before $h=0$ lie outside its scope; these become frequent at lower sweep rates and are analyzed separately in Sec.~\ref{sec:adiabatic}.

	\subsection{Parameter-free two-channel approximation}

 Let the conditioned ensemble be divided into two channels: trajectories that escape before $h_{\rm s}$, with probability $w_{\rm th}$, and trajectories that survive beyond it, with probability $w_{\rm det}=S_+^{\rm FP}(h_{\rm s})$,  so that $w_{\rm th}+w_{\rm det}=1$ by construction:
 \begin{equation}
 w_{\rm th} =\int_0^{h_{\rm s}}f_+^{\rm FP}(h)\,\mathrm{d}h.
 \end{equation}

\begin{figure*}[htbp]
		\centering
		\includegraphics[
		width=0.96\textwidth
		]{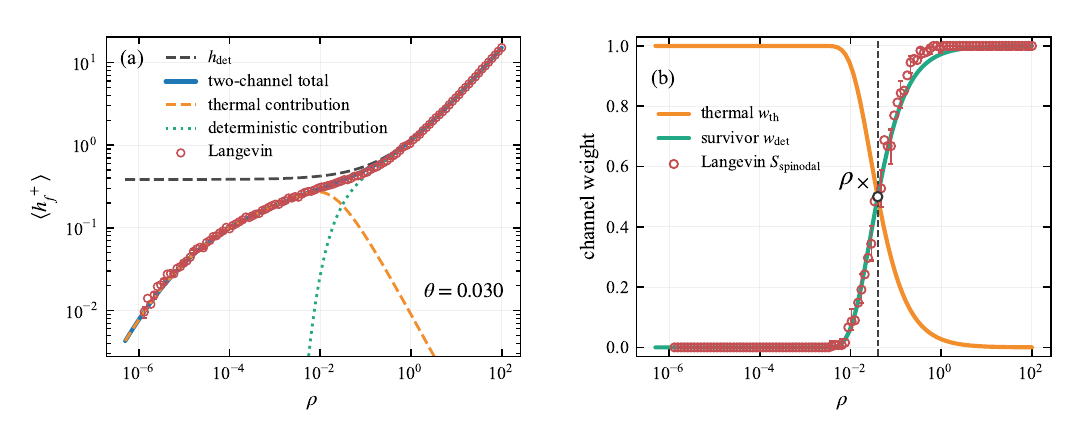}
		\caption{
			Comparison between the two-channel model and the Langevin equation results for $\theta=0.030$. (a) $\langle h_f^+\rangle$ (red open circles) from the Langevin equation, Eq.(\ref{Eq:Lgeq}),  and  $\langle h_f^+\rangle_{\rm two}$ (blue solid line) from the two-channel model. The green and orange dashed lines are the deterministic and thermal escape contributions, respectively; the gray dashed line is the deterministic result $h_{\rm det}(\rho)$. (b) Channel weights $w_{\rm det}$ and $w_{\rm th}$ (solid lines), compared with $S_{\rm spinodal}$ from the Langevin equation solution (red open circles). The crossover rate $\rho_\times$ is defined by $w_{\rm det}=w_{\rm th}=1/2$.
		}
		\label{fig:two_channel}
	\end{figure*}

The conditional mean escape field $\langle h_f^+\rangle$ is then approximated by the two-channel formula using $f_+^{\rm FP}(h)$ and $w_{\rm det}$:
    \begin{align} \label{eq:two-channel}
		\langle h_f^+\rangle_{\rm two} 
        &= \int_0^{h_{\rm s}}h f_+^{\rm FP}(h)\,\mathrm{d}h + w_{\rm det}h_{\rm det}(\rho) \nonumber \\
         &=h_{\rm det}(\rho)
                        +\int_0^{h_{\rm s}}
                        \left[h-h_{\rm det}(\rho)\right]
                        f_+^{\rm FP}(h)\,\mathrm{d}h.
                         \end{align}
The two terms in the first line of Eq.~\eqref{eq:two-channel} are the thermal-escape contribution and the deterministic-delay contribution, 
shown as the orange and green dashed lines in Fig.~\ref{fig:two_channel}(a), respectively.
The second line uses $w_{\rm th}=1-w_{\rm det}$ and makes the interpretation explicit: $h_{\rm det}(\rho)$ is the noise-free baseline, while the integral gives the departure produced by probability transferred to earlier, pre-spinodal escape fields. All quantities are determined independently by the absorbing FP problem Eq.(\ref{eq:eigen_eq}) and the noise-free dynamics.
	
Figure~\ref{fig:two_channel}(b) shows $w_{\rm det}$ and $w_{\rm th}$, together with $S_{\rm spinodal}$ obtained by solving Eq.(\ref{Eq:Lgeq}), versus $\rho$. The probability $w_{\rm det}$ follows the overall trend of $S_{\rm spinodal}$, with some deviations in the crossover region. 
Figure~\ref{fig:two_channel}(a) shows that $\langle h_f^+\rangle_{\rm two}$ obtained using Eq.~\eqref{eq:two-channel} reproduces $\langle h_f^+\rangle$ computed from Eq.(\ref{Eq:Lgeq}) directly over the displayed rate range. 
The remaining deviations may arise from the limitations of the frozen-field approximation near the spinodal and the neglect of thermal fluctuations in the post-spinodal dynamics.
As the rate is reduced, the growing pre-spinodal escape probability $w_{\rm th}$, as shown in Fig.~\ref{fig:two_channel}(b), transfers probability to smaller escape fields, so that $\langle h_f^+\rangle_{\rm two}$ falls increasingly below the deterministic first-escape field $h_{\rm det}(\rho)$ (the gray dashed line in Fig.~\ref{fig:two_channel}(a)). 
On the other hand,  on the high-rate side, $\langle h_f^+\rangle_{\rm two}\to h_{\rm det}$, since $w_{\rm det}$ dominates the two channels and recovers the deterministic dynamics.

	\subsection{ Channel-crossover rate and scaling collapse}
	
\begin{figure*}[htbp]
		\centering
		\includegraphics[
		width=0.96\textwidth
		]{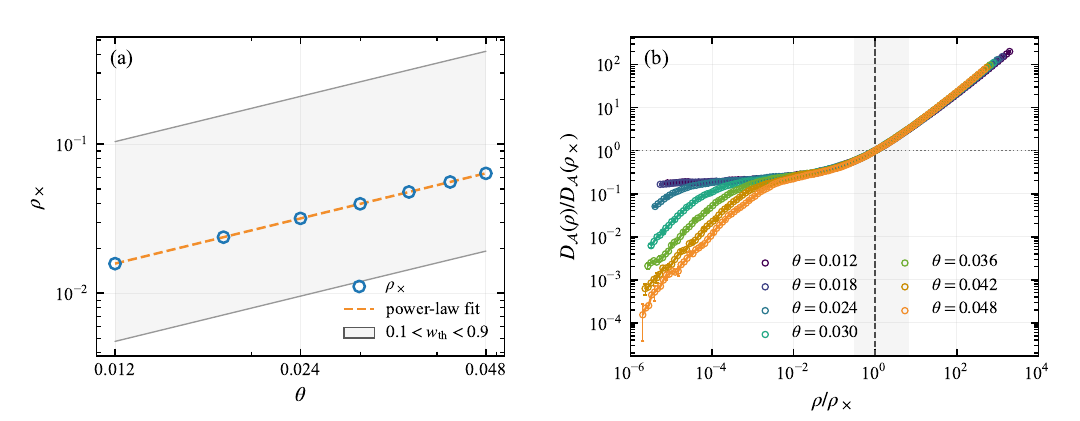}
		\caption{
			Properties of the crossover rate $\rho_\times$. (a) $\rho_\times$(blue open circles) as a function of $\theta$. The orange dashed line is a power-law fit to $\rho_\times$. The gray region marks the range $0.1<w_{\rm th}<0.9$, which represents the crossover region of the two channels.
(b) $D_\mathcal{A}(\rho)/D_{\mathcal A}(\rho_\times)$ versus $\rho/\rho_\times$ for different $\theta$. The curves collapse well for sufficiently large $\rho/\rho_\times$. The gray shaded region marks the range $0.1<w_{\rm th}<0.9$.
		}
		\label{fig:crossover}
	\end{figure*}

The two weights $w_{\rm th}$ and $w_{\rm det}$ exchange dominance as the sweep rate varies. The equal-weight point, $w_{\rm det}=w_{\rm th}=1/2$, therefore defines a natural mechanism-crossover rate $\rho_\times$, as exhibited in Fig.~\ref{fig:two_channel}(b).
We find that $\rho_\times$ follows a power-law dependence on temperature, as illustrated in Fig.~\ref{fig:crossover}(a),
    \begin{equation}\label{Eq:rho_cross}
         \rho_\times \simeq 1.35 \theta^{\beta}, 
    \end{equation}
with $\beta =1.0060$, indicating an approximately linear dependence on $\theta$. The weak-noise expansion near the spinodal gives $\rho_\times\simeq 1.26475\,\theta$ to leading order (Appendix~\ref{append:spinodal_crossover}).

We define a mechanism-crossover region of $\rho_1 <\rho <\rho_2$ corresponding to the region $0.9>w_{\rm th}>0.1$, which shifts together with $\rho_\times$, as displayed in
Fig.~\ref{fig:crossover}(a).

As demonstrated by Fig.~\ref{fig:crossover}(b), the normalized log-rate derivative $D_\mathcal{A}(\rho)/D_{\mathcal A}(\rho_\times)$
exhibits a clear collapse across temperatures when plotted against \(\rho/\rho_\times\) for sufficiently large $\rho/\rho_\times$.
Thus, $\rho_\times$ is a characteristic rate scale determined by $\theta$. Rescaling $\rho$ by $\rho_\times$ reveals consistency among systems at different temperatures over a broad range of sweep rates, extending beyond the equal-weight crossover region into the high-rate regime.
Much below $\rho_\times$, the curves separate,
$D_{\mathcal A}(\rho)$ is described by other characteristic rates, as will be discussed in Sec. \ref{sec:adiabatic}.

The first-escape description developed above is closely related to the first-passage approach of Mahato and Shenoy \cite{Mahato1993}, who obtained the jump-field distribution by accumulating fixed-field first-passage probabilities along the sweep.
Mathematically analogous expressions for the survival probability and first-passage distribution were derived in Ref.~\cite{Schindler2005} for a periodically driven process with an absorbing boundary.
Unlike Mahato and Shenoy, who defined passage by arrival at the stable minimum, we use the barrier top and its continuation beyond the spinodal as the first-escape threshold.
This definition distinguishes pre-spinodal from post-spinodal first escapes rather than characterizing completed interwell transitions, and provides the basis for identifying the channel-crossover rate $\rho_\times$.
	
\section{Linear scaling of hysteresis-loop area across temperatures below the adiabatic rate}    
    \label{sec:adiabatic}
	As the sweep rate decreases further, the dynamics become increasingly noise-dominated. In this regime, two new features emerge: escape before $h=0$ and repeated back-and-forth crossings of the barrier, neither of which is captured by the two-channel approximation where $S_0 \sim 1$ is assumed.

	Consider the probability $p_L(0)$ that the system lies to the left of the central barrier at $h=0$:
\begin{equation}
		p_L(0)=P(x(h=0)<0).
\end{equation}
This includes both trajectories that have not yet escaped or have escaped before $h=0$ and returned to the left side. Their difference therefore defines the return probability,
	\begin{equation}\label{eq:R0}
		R_0(\rho,\theta)=p_L(0)-S_0.
	\end{equation}
When $R_0$ is high, the system jumps back and forth between the two wells. The first escape then no longer captures the overall dynamics and the probe $h_f^+$ loses its 
  ▎ representativeness. 

   In this section,  we introduce an adiabatic mixing scale $\rho_{\rm ad}$ in this extremely low-rate regime and explore its physical significance through $S_0$ and $R_0$.

\begin{figure*}[htbp]
		\centering
		\includegraphics[
		width=0.96\textwidth
		]{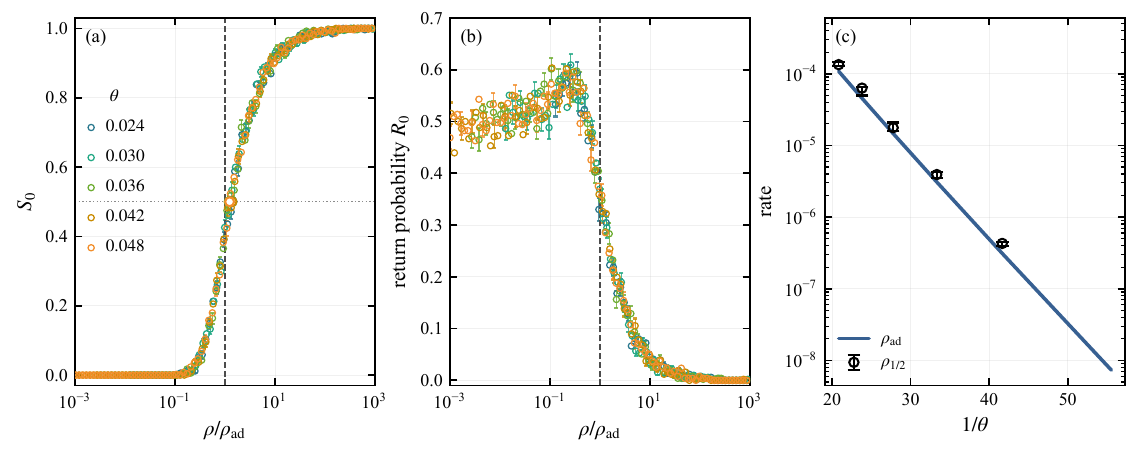}
		\caption{
			Loss of probe representativeness and properties of the adiabatic mixing scale $\rho_{\rm ad}$. (a) $S_0$, obtained by numerical solutions of Eq.(\ref{Eq:Lgeq}), as a function of $\rho/\rho_{\rm ad}$. When $\rho\ll\rho_{\rm ad}$, $S_0$ drops rapidly toward $0$. (b) $R_0$ as a function of $\rho/\rho_{\rm ad}$, computed from the numerical solutions of Eq.(\ref{Eq:Lgeq}) via Eq.(\ref{eq:R0}). For $\rho\gg\rho_{\rm ad}$, $R_0$ is close to $0$, whereas for $\rho<\rho_{\rm ad}$ it grows and eventually tends to $1/2$. 
            (c) compares $\rho_{\rm ad}$ computed from the Fokker--Planck spectrum with the rate $\rho_{1/2}$ at which $S_0=1/2$, obtained from numerical solutions of the Langevin equation; the two show nearly identical trends.
		}
		\label{fig:probe_loss}
	\end{figure*}
    
	\subsection{Adiabatic scale $\rho_{\rm ad}$}

For a fixed $h$ and $\theta$, the equilibrium probability density is given by
	\begin{equation}\label{eq:eq_distribution}
p(x,h)=\frac{1}{Z(h, \theta)} \exp\left[-\frac{U(x;h)}{\theta}\right],
	\end{equation}
where $U(x;h)$ is given by Eq. (\ref{eq:U}) and $Z(h,\theta)$ is the partition function.
	The field scale over which the probability changes appreciably is $\Delta h_{\rm eq}\sim\theta$,  corresponding to a driving time scale $\tau_{\rm drive}\sim \theta/\rho$.
	
The stationary $p(x,h)$ can also be obtained by solving the FP equation, Eq.(\ref{eq:FP}). Imposing zero-flux boundary conditions sufficiently far to the left and to the right of the well, we solve the eigenvalue equation
	\begin{equation}\label{eq:eigen_eq_2}
		\mathcal L_h\psi_n = -\lambda_n(h,\theta)\psi_n,
	\end{equation}
with eigenvalues ordered as $0=\lambda_0(h,\theta)<\lambda_1(h,\theta)<\cdots$.  The stationary probability is then given by the zero-eigenvalue mode, $p(x,h)=\psi_0(x,h)$, and
the eigenvalue $\lambda_1(h,\theta)$ determines the characteristic rate at which the system approaches equilibrium. At $h=0$, the corresponding mixing timescale  is $\tau_{\rm mix}=1/\lambda_1(0,\theta)$.

The adiabatic scale $\rho_{\rm ad}=\theta\lambda_1(0,\theta)$ is defined by the condition $\tau_{\rm drive}\sim\tau_{\rm mix}$. For sweep rates well below this scale, the system remains close to instantaneous equilibrium, and the sweep can be treated as a small perturbation about equilibrium.

At $h=0$, the slowest nonstationary mode of the zero-flux problem is odd and vanishes at the barrier top. With the same outer zero-flux boundary, its restriction to the left half-domain is the principal mode of the absorbing problem of Eq.~\eqref{eq:eigen_eq}. In the low-noise two-state approximation, crossings in both directions erase an occupancy imbalance between the wells, and the mixing rate $\lambda_1(0,\theta)$ is given by the sum of the two one-way transition rates,
		\begin{equation}\label{Eq:lambda_kramers}
			\begin{aligned}
				\lambda_1(0,\theta)&=\kappa_0(0,\theta)\\
				&\simeq k_{L\to R}(0,\theta)+k_{R\to L}(0,\theta).
			\end{aligned}
		\end{equation}
Here $k_{L\to R}$ and $k_{R\to L}$ are the one-way transition rates from the left well to the right and vice versa. At $h=0$, each is approximately $\kappa_0(0,\theta)/2$ in the low-noise limit, since a trajectory first reaching the symmetric barrier top has equal probabilities of reaching either well. The zero-field barrier height is $\Delta U=1/4$, giving the Kramers estimate $(\sqrt2/2\pi)e^{-1/(4\theta)}$ for each transition rate \cite{Kramers1940}. Their sum gives
	\begin{equation}\label{Eq:rho_ad}
		\rho_{\rm ad}(\theta) \simeq \frac{\sqrt2}{\pi}\theta e^{-1/(4\theta)}.
	\end{equation}

Figure~\ref{fig:probe_loss}(a) and (b) show $S_0$ and $R_0$ for different $\theta$ as functions of rescaled sweep rate $\rho/\rho_{\rm ad}$, respectively. 
When plotted against $\rho/\rho_{\rm ad}(\theta)$, the $S_0(\rho)$ and $R_0(\rho)$ curves at various temperatures collapse. 
Moreover, when $\rho$ falls below the adiabatic mixing scale $\rho_{\rm ad}(\theta)$, $S_0(\rho)$ decreases and gradually tends to $0$, which means that most trajectories escape before $h=0$ under the dominance of noise. Meanwhile, $R_0$ approaches the equilibrium value $1/2$, suggesting many trajectories cross the barrier more than once. In this regime, the first-escape field $h_f^+$ no longer determines the macroscopic behavior of the system and the probe loses its representativeness.

	\subsection{Linear response regime}

	\begin{figure*}[htbp]
		\centering
		\includegraphics[
		width=0.96\textwidth
		]{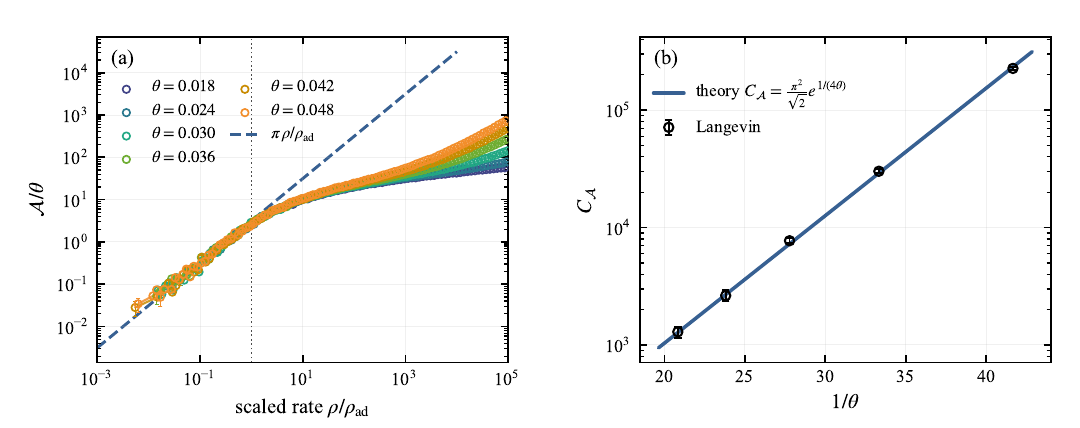}
		\caption{
			Low-rate behavior of the hysteresis-loop area.
  (a) $\mathcal{A}/\theta$ as a function of the scaled sweep rate
  $\rho/\rho_{\rm ad}$ for six values of $\theta$, obtained from numerical solutions of the Langevin equation, Eq. (\ref{Eq:Lgeq}).
  The vertical dotted line marks
  $\rho=\rho_{\rm ad}$. For $\rho\lesssim\rho_{\rm ad}$, the data at
  different temperatures collapse onto the
  dashed line $\mathcal{A}/\theta=\pi\rho/\rho_{\rm ad}$.
  (b) $C_{\mathcal{A}}(\theta)$ versus $1/\theta$.  
The theoretical curve (blue solid line) is in excellent agreement with the results from the Langevin equation (black open circles), where $C_{\mathcal{A}}$ is obtained by averaging $\mathcal A/\rho$ over points with $\rho<\rho_{\rm ad}$. 
		}
		\label{fig:D_A}
	\end{figure*}

In this low-sweep-rate regime, the curves of
$\mathcal A/\theta$ at different temperatures also collapse onto the
line $\pi\rho/\rho_{\rm ad}$ for $\rho<\rho_{\rm ad}(\theta)$, as shown in Fig.\ref{fig:D_A} (a).
This is consistent with the low-rate behavior already visible in Fig.~\ref{fig:area_vs_rate}(b). Consequently, the hysteresis-loop area scales linearly with $\rho$,
\begin{equation}\label{eq:Alinear}
    \mathcal{A}=C_{\mathcal A}(\theta) \rho.
\end{equation}
The prefactor $C_{\mathcal A}(\theta)$ can be derived within a small-noise two-state approximation\cite{Phillips1994}:
\begin{equation}\label{eq:C_A}
        C_{\mathcal A}(\theta) \simeq \frac{\pi^2}{\sqrt{2}} e^{\frac{1}{4\theta}},
    \end{equation}
see Appendix~\ref{append:C_A} for details. 

    Figure~\ref{fig:D_A}(b) shows $C_{\mathcal A}(\theta)$ as a function of $1/\theta$. The black open circles, obtained by 
    averaging the ratio $\mathcal A/\rho$ over the simulated rates with
     $\rho<\rho_{\rm ad}$, are in excellent agreement with the theoretical curve Eq.(\ref{eq:C_A}). 
 
The linear-response coefficient satisfies $C_{\mathcal A}(\theta)\simeq\pi/\lambda_1(0,\theta)$. Since $\rho_{\rm ad}=\theta\lambda_1(0,\theta)$, the low-rate area can be written as
	\begin{equation}\label{eq:local_area_scaling}
		\mathcal A
		\simeq\pi\frac{ \theta}{\rho_{\rm ad}(\theta)} \rho.
	\end{equation}

We note that Eqs.(\ref{eq:Alinear}) and (\ref{eq:C_A}) together establish a temperature-dependent scaling relation.
The formal expression for $C_{\mathcal A}(\theta)$ above coincides with that obtained by Phillips et al.~\cite{Phillips1994} up to a protocol-dependent factor: their derivation was performed for a sinusoidal driving protocol, with $\rho$ interpreted as the angular frequency.

	\section{Discussion and Conclusion}\label{sec:discussion}
    
	We have studied the scaling of the excess hysteresis-loop area in a spatially uniform overdamped stochastic $\phi^4$ model under a triangular field sweep. Nondimensionalization reduces the driven problem to the sweep rate $\rho$ and temperature $\theta$ for a fixed dimensionless protocol and preparation. We numerically solved the Langevin equation and examined the ensemble-averaged loop area through its logarithmic rate derivative $D_{\mathcal A}$, which allows the proposed power-law behavior to be tested without independently determining the rate-independent offset $\mathcal A_{\rm off}$. We find that the area response is compatible with the exponent $\alpha=2/3$ on the high-rate side and crosses over to $\alpha=1$ at sufficiently slow rates, with no evidence for a temperature-independent $\alpha=1/3$ over the rate window studied.
    
To explain the numerical results, we develop a theoretical framework based on the first-escape field 
and Fokker--Planck spectral calculations, identifying two characteristic rate scales that govern
distinct dynamical regimes. 

The crossover rate $\rho_\times$ marks the boundary between the deterministic-dominated and the stochastic-dominated regimes. Above it, deterministic switching 
dominates, and the area response retains the $2/3$ behavior of the noise-free limit. Below it, thermal activation takes over, and pre-spinodal escapes progressively displace the switching field. 
At much lower rates, the adiabatic mixing scale $\rho_{\rm ad}$ sets the onset of near-equilibrium dynamics,  where repeated barrier crossings equilibrate the system on the sweeping time scale. Below this scale, the area response becomes linear in $\rho$, with curves at different temperatures collapsing as a function of $\rho/\rho_{\rm ad}$. 

The distinct temperature dependences of these scales 
imply that no single rescaling of the sweep rate can capture both crossovers.

The first-escape crossover rate $\rho_\times$ grows nearly linearly with temperature, as does the reference rate $v_P$ on the coercivity plateau \cite{chenmiao-prl2026,chenmiao-pre2026}.
The adiabatic rate $\rho_{\rm ad}$, set by interwell mixing, falls exponentially as the temperature is lowered.
A fixed slow sweep can therefore leave the linear-response regime and enter the widening interval $\rho_{\rm ad}<\rho<\rho_\times$.
This provides a kinetic interpretation of the broadening of the coercivity plateau upon cooling, consistent with the noncommuting slow-sweep and weak-noise limits identified by Chen et al.~\cite{chenmiao-prl2026}.

The present analysis is restricted to a spatially uniform overdamped model and the specified driving protocol. The frozen-field two-channel approximation assumes sufficiently rapid relaxation within the surviving ensemble and represents post-spinodal survivors by the deterministic switching field. This approximation becomes inadequate when early escapes and repeated returns are frequent, while the explicit activated expressions additionally require small noise. Extending the analysis to spatial systems will require accounting for nucleation, growth, and collective switching. A useful next step is to formulate a description in terms of metastable-state occupations and transition rates~\cite{Kim2010}, retaining transitions in both directions, and to test whether independently defined escape and mixing scales continue to organize the macroscopic response.

\begin{acknowledgements}
We thank Y. H. Ma for helpful discussions.
W.G. acknowledges support from the National Natural Science Foundation of China under Grant No.~12574252.
This work was also supported by the National Innovation Training Program for College Students under Grant No.~202610027027.
\end{acknowledgements}
    	
	\bibliography{ref} 
	
	\appendix
	\section{ More results from two-channel model}
	\label{append:more_two_channels}

    \begin{figure*}[htbp]
		\centering
		\includegraphics[
		width=0.96\textwidth
		]{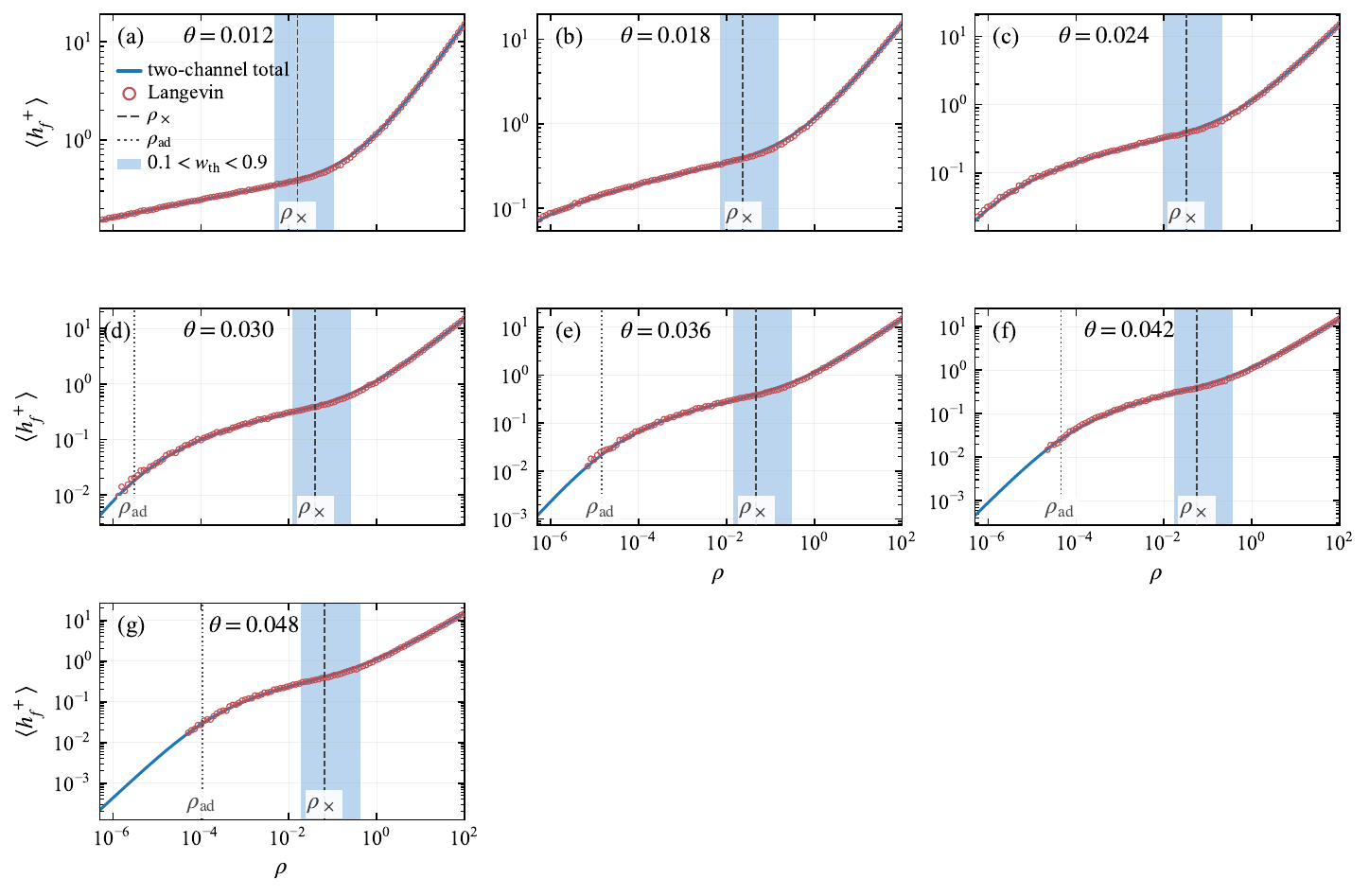}
		\caption{
			Comparison of the two-channel first-escape model with numerical results of the Langevin equation Eq.(\ref{Eq:Lgeq}) for different dimensionless temperatures $\theta$. The panels show  the mean first-escape field $\langle h_f^+\rangle$ versus $\rho$ for $\theta = 0.012, 0.018, 0.024, 0.030, 0.036, 0.042$ and $0.048$, respectively. The parameter-free two-channel predictions (solid lines) are compared with direct numerical simulations (open symbols).
		}
		\label{fig:more_theta}
	\end{figure*}
    
    Figure~\ref{fig:more_theta} provides additional results corresponding to  Fig.~\ref{fig:two_channel}. The results for various $\theta$ are shown below, from which it can be seen that the two-channel model reproduces the numerical solutions of the Langevin equation Eq.(\ref{Eq:Lgeq}) reasonably well.

    \section{Weak-noise estimate of the crossover rate $\rho_\times$}
		\label{append:spinodal_crossover}

		At the crossover rate, half of the trajectories that have survived up to $h=0$ survive to the spinodal. The equal-weight condition $S_+^{\rm FP}(h_s)=1/2$ in Eq.~\eqref{eq:FP_s_+} gives
		\begin{equation}
			\rho_\times=\frac{1}{\ln 2}\int_0^{h_s}\kappa_0(h,\theta)\,\mathrm{d}h .
		\end{equation}
		At small $\theta$, the main contribution comes from fields close to $h_s$. About $x_s=-1/\sqrt{3}$, the drift is $x-x^3+h=\sqrt{3}(x-x_s)^2-(h_s-h)-(x-x_s)^3$. Keeping the leading terms and introducing
		\begin{equation}
			y=(x-x_s)(\sqrt{3}/\theta)^{1/3},\qquad
			\delta=\frac{h_s-h}{3^{1/6}\theta^{2/3}},
		\end{equation}
		we obtain the frozen-field Fokker--Planck operator
		\begin{equation}
			\mathcal L_h p\simeq (3\theta)^{1/3}
			\left\{\partial_y\big[(\delta-y^2)p\big]+\partial_y^2p\right\}.
		\end{equation}
		The barrier top at $y=\sqrt{\delta}$ is absorbing, and the probability flux vanishes at the far left. Denoting the lowest decay rate of the operator in braces by $\Lambda_0(\delta)$, we obtain the scaling form
		\begin{equation}
			\kappa_0(h,\theta)\simeq (3\theta)^{1/3}
			\Lambda_0\!\left(\frac{h_s-h}{3^{1/6}\theta^{2/3}}\right).
		\end{equation}
		The decay rate is thus of order $\theta^{1/3}$ over a field interval of width of order $\theta^{2/3}$. On changing variables from $h$ to $\delta$, the upper integration limit becomes $h_s/(3^{1/6}\theta^{2/3})$. It can be extended to infinity in the weak-noise limit since $\Lambda_0(\delta)$ decays exponentially at large $\delta$. Hence
		\begin{equation}
			\rho_\times\sim\frac{\sqrt{3}\,\theta}{\ln 2}
			\int_0^\infty\Lambda_0(\delta)\,\mathrm{d}\delta
			\simeq 1.26475\,\theta ,
		\end{equation}
		where numerical integration gives $\int_0^\infty\Lambda_0(\delta)\,\mathrm{d}\delta\simeq 0.5061395$.

\begin{figure}[htbp]
			\centering
			\includegraphics[width=\columnwidth]{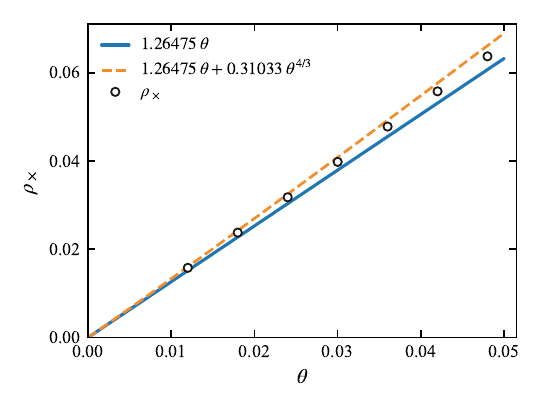}
			\caption{Weak-noise estimate of the crossover rate. Open circles show $\rho_\times$ obtained using the equal-weight condition $w_{\rm th}=1/2$. The solid line gives the leading term, and the dashed line includes the first correction.}
			\label{fig:spinodal_crossover}
		\end{figure}

		With $\mu=\theta^{1/3}/3^{2/3}$, the cubic term in the drift adds $\mu\,\partial_y(y^3p)$ to the operator in braces and shifts the absorbing boundary to $y=\sqrt{\delta}+\mu\delta/2+O(\mu^2)$.
		The resulting decay rate is $\Lambda_0(\delta)+\mu\Lambda_0^{(1)}(\delta)+O(\mu^2)$, with $\int_0^\infty\Lambda_0^{(1)}(\delta)\,\mathrm{d}\delta\simeq 0.2583241$, giving
		\begin{equation}
			\rho_\times=1.26475\,\theta+0.31033\,\theta^{4/3}+O(\theta^{5/3}).
		\end{equation}
		Figure~\ref{fig:spinodal_crossover} compares the two estimates with the numerical results for the full quartic potential.
    
    \section{Approximate expression for $C_{\mathcal{A}}$}
		\label{append:C_A}
		
		Following Ref.~\cite{Phillips1994}, we can derive an expression for $C_{\mathcal{A}}$ in the small-noise and low-rate regime. Although Ref.~\cite{Phillips1994} considers a sinusoidal magnetic field, whereas here we consider a triangular waveform, the analogy in reasoning is straightforward.

        In this case, we adopt a two-state approximation in which the system switches between the left well at \(x=-1\) and the right well at \(x=1\). Since the external field is small, the depths of the two wells are similar, and the coordinates of the well bottoms are nearly independent of $h$. The potential energy differences between the left/right wells (at $x\simeq \mp1$) and the central barrier (at $x\simeq 0$) are then approximately $\frac14 \mp h$.
		
		Now, using Kramers' formula \cite{Kramers1940}, we obtain the one-way transition rates between the wells
		\begin{equation}
			\begin{aligned}
				k_{L\to R}(h,\theta)&=\frac{\sqrt{2}}{2\pi}\exp{\left(-\frac{1}{4\theta}+\frac{h}{\theta}\right)} \\
				k_{R\to L}(h,\theta)&=\frac{\sqrt{2}}{2\pi}\exp{\left(-\frac{1}{4\theta}-\frac{h}{\theta}\right)}
			\end{aligned}
		\end{equation}
		
		In the two-state approximation, the relaxation rate is given by the sum of these rates
		\begin{equation}
			\begin{aligned}
				\lambda_1(h,\theta)&\simeq k_{L\to R}(h,\theta)+k_{R\to L}(h,\theta)\\
				&\simeq \lambda_1(0,\theta)\cosh\left(\frac{h}{\theta}\right).
			\end{aligned}
		\end{equation}
		
		Under the two-state approximation, the probabilities of occupying the states $x=-1$ and $x=1$ are denoted by $p_{-1}$ and $p_{1}$, respectively, and their evolution satisfies	
		\begin{equation}
			\left\{
			\begin{array}{l}
				\begin{matrix}
					\cfrac{\mathrm{d}p_{-1}}{\mathrm{d}s} = -k_{L\to R}p_{-1} + k_{R\to L}p_{1}\\
					\cfrac{\mathrm{d}p_{1}}{\mathrm{d}s} = -k_{R\to L}p_{1} + k_{L\to R}p_{-1}
				\end{matrix}
			\end{array}
			\right.
		\end{equation}
		
		Using $\langle x\rangle = p_1 - p_{-1}$, we obtain	
		\begin{equation}
			\frac{\mathrm{d}\langle x\rangle}{\mathrm{d}s} = k_{L\to R} - k_{R\to L} - (k_{L\to R} + k_{R\to L}) \langle x\rangle
		\end{equation}
		
		For the upward sweep, substituting the explicit expressions yields
		\begin{equation}
			\frac{\rho}{\lambda_1(0,\theta)}\frac{\mathrm{d}\langle x\rangle}{\mathrm{d}h} = \sinh\left(\frac{h}{\theta}\right) - \cosh\left(\frac{h}{\theta}\right) \langle x\rangle
		\end{equation}
		
		Considering the case where $\epsilon=\rho/\rho_{\rm ad}$ is small, we can perform a perturbation expansion of the equation.		
		\begin{equation}
			\begin{aligned}
				&\theta\epsilon\frac{\mathrm{d}}{\mathrm{d}h}\left(\langle x\rangle_0 + \epsilon\langle x\rangle_1 + o(\epsilon)\right) \\
				= &\sinh\left(\frac{h}{\theta}\right) - \cosh\left(\frac{h}{\theta}\right) \left(\langle x\rangle_0 + \epsilon\langle x\rangle_1 + o(\epsilon)\right)
			\end{aligned}
		\end{equation}
		
		The zeroth-order term in $\epsilon$ gives $\langle x\rangle_0 = \tanh\left(h/\theta\right) = \langle x\rangle_{\rm eq}$, which is the equilibrium average magnetization. The first-order term is then obtained as:	
		\begin{equation}
			\langle x\rangle = \tanh\left(\frac{h}{\theta}\right) - \epsilon \operatorname{sech}^3\left(\frac{h}{\theta}\right) + o(\epsilon)
		\end{equation}
		
		The ensemble-averaged hysteresis loop area is determined by $\delta\langle x\rangle=\langle x\rangle-\langle x\rangle_{\rm eq}$ on the upward sweep. The first-order correction has the opposite sign on the downward sweep. For $h_{\max}\gg\theta$, the loop area can be approximated by
		\begin{equation}
			\begin{aligned}
				\mathcal{A} &\simeq -2\int_{-\infty}^{+\infty}\delta\langle x\rangle\,\mathrm{d}h\\
				&\simeq 2\epsilon\int_{-\infty}^{+\infty}\operatorname{sech}^3\left(\frac{h}{\theta}\right)\,\mathrm{d}h
				=\frac{\pi\rho}{\lambda_1(0,\theta)}.
			\end{aligned}
		\end{equation}
		
		Consequently, we obtain:
		\begin{equation}
			C_{\mathcal{A}} \simeq \frac{\pi^2}{\sqrt{2}}\exp{\left(\frac{1}{4\theta}\right)}
		\end{equation}
    
	\end{CJK*}
\end{document}